\documentclass[
    pra,
    superscriptaddress,
    twocolumn,
    aps,
    10pt,
    nofootinbib,
]{revtex4-2}

\usepackage{graphicx}  %
\usepackage{import}
\usepackage{hyperref}  %
\usepackage{mathtools}  %
\usepackage{multirow}  %
\usepackage{makecell}

\DeclarePairedDelimiter\ket{\lvert}{\rangle}
\DeclarePairedDelimiterX\braket[2]{\langle}{\rangle}{#1\,\delimsize\vert\,\mathopen{}#2}
\usepackage{xcolor}
\usepackage[en-US]{datetime2}  %
\renewcommand{\footnotesize}{\scriptsize}

\begin{document}

\title{Deployment of O-band Polarization-Entanglement Quantum \\
Key Distribution with Co-Propagating Classical Channel}

\author{Justin~Yu~Xiang~\surname{Peh}}
\affiliation{Centre for Quantum Technologies, National University of Singapore, 3 Science Drive 2, Singapore 117543}
\author{Syed~Abdullah~\surname{Aljunid}}
\affiliation{S-Fifteen Instruments Pte. Ltd., 71 Ayer Rajah Crescent, Singapore 139951}
\author{Hou~Shun~\surname{Poh}}
\affiliation{Centre for Quantum Technologies, National University of Singapore, 3 Science Drive 2, Singapore 117543}
\author{Darren~Ming~Zhi~\surname{Koh}}
\affiliation{Centre for Quantum Technologies, National University of Singapore, 3 Science Drive 2, Singapore 117543}
\author{W.~Cyrus~\surname{Proctor}}
\affiliation{S-Fifteen Instruments Pte. Ltd., 71 Ayer Rajah Crescent, Singapore 139951}
\affiliation{Amazon Web Services (AWS), 11815 Alterra Parkway Suite 900, Austin, TX 78758, USA}  %
\author{Lijiong~\surname{Shen}}
\affiliation{School of Physics, Hangzhou Normal University, Hangzhou, Zhejiang 311121, China}
\author{Christian~\surname{Kurtsiefer}}
\email{christian.kurtsiefer@gmail.com}
\affiliation{Centre for Quantum Technologies, National University of Singapore, 3 Science Drive 2, Singapore 117543}
\affiliation{Department of Physics, National University of Singapore, 2 Science Drive 3, Singapore 117542}

\date{\today}

\begin{abstract}
  We demonstrate polarization-entanglement-based QKD using the BBM92 protocol over 29.5\,km of deployed metropolitan telecommunication fiber shared with a bidirectional classical communication link.
  A wavelength-asymmetric source generates entangled photon pairs at 586\,nm and 1310\,nm, enabling local detection with silicon avalanche photodiodes and remote detection with InGaAs avalanche photodiodes.
  We characterize forward spontaneous Raman scattering from the 1550\,nm classical channel and suppress classical-channel noise through spectral filtering and optimization of classical launch powers.
  Active polarization control compensates for polarization drifts in the deployed fiber, while photon-correlation-based timing and frequency correction eliminates the need for an external frequency reference.
  Over a nine-day field deployment, the system achieves an average secret key rate of 60\,bits/s with an average quantum bit error rate of 6.7\%.
  By combining classical-channel coexistence, photodetection with commercial avalanche detectors, active polarization stabilization, and reference-free synchronization in a single field-deployed system, our work establishes a practical approach towards integrating entanglement-based QKD into existing metropolitan optical networks.
\end{abstract}

\maketitle

\section{Introduction}

Quantum key distribution (QKD) provides information-theoretically secure key exchange~\cite{scaraniSecurityPracticalQuantum2009a} between two remote parties, bounded only by the laws of quantum physics.
Early QKD proposals like BB84~\cite{bennettQuantumCryptographyPublic1984} have since been extended to other protocols such as BBM92~\cite{bennettQuantumCryptographyBell1992} which use entanglement as a resource.
The BBM92 protocol is well-suited for metropolitan-scale networks due to its balance between security and usability, particularly in mitigating source side-channel attacks~\cite{waksSecurityQuantumKey2002a} whilst providing practical key rates.

Fiber-based BBM92 QKD systems generally use the C-band optical spectrum (1530--1565\,nm) for the quantum signal~\cite{treiberFullyAutomatedEntanglementbased2009,wengerowskyEntanglementDistribution96kmlong2019,neumannContinuousEntanglementDistribution2022a,clark2025coexistence}, leveraging the low-loss optical window in standard telecommunication fibers to increase key rates.
This however comes at the expense of higher quantum bit-error rates (QBER) due to noise from strong chromatic dispersion effects~\cite{treiberFullyAutomatedEntanglementbased2009,wengerowskyEntanglementDistribution96kmlong2019}, as well as Raman and Brillouin scattering~\cite{smithOpticalPowerHandling1972,auyeungSpontaneousStimulatedRaman1978} when running classical co-propagating traffic within the same fiber~\cite{fan2023energy,sanz2025adapting}.

In contrast, the O-band optical spectrum (1260--1360\,nm) includes the zero-dispersion window of these fibers near 1310\,nm wavelength, which are already deployed as part of existing telecommunication infrastructure~\cite{itutg652,itutg657}.
This facilitates interoperability with existing classical traffic~\cite{townsend1997simultaneous} deployed on the ITU-T G.698.4 dense-wavelength division multiplexing (DWDM) channel grids spanning the C-band spectrum~\cite{itutg698}, without the need for dedicated dark fibers.
The corresponding scattering noise is predominantly from spontaneous Raman scattering into the more energetic anti-Stokes O-band~\cite{singhNONLINEARSCATTERINGEFFECTS2007}.

In this paper, we demonstrate O-band BBM92 QKD co-propagating with C-band classical traffic over 29.5\,km of deployed standard telecommunication fibers, using commercial off-the-shelf avalanche photodetectors (APDs).
Using a highly wavelength-asymmetric polarization-entangled photon pair source~\cite{shenDistributingPolarizationEntangled2022}, we generate photon pairs with an intrinsically narrow bandwidth~(120\,GHz) that can be efficiently filtered with a bandpass filter for rejection of scattering noise. We achieve an average secret key rate of 60\,bits/s over a continuous nine-day QKD deployment run.

\section{Experimental Setup}
\label{section:setup}

\begin{figure*}
  \centering
  \includegraphics[width=0.9\linewidth]{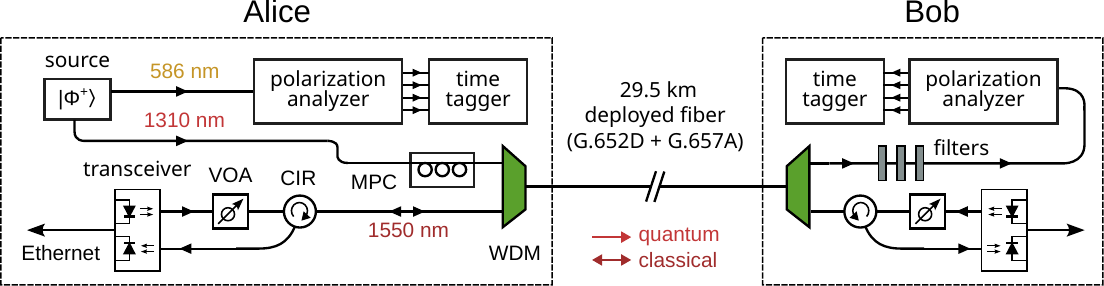}
  \caption{\label{setup}
  Simplified schematic of the experimental setup.
  The source generates polarization-entangled photon pairs of wavelengths 586\,nm and 1310\,nm in the $\ket{\Phi^{+}}$ Bell state, whose correlated detections are used for timing synchronization and key distillation.
  Classical communication between Alice and Bob is performed over a bidirectional optical link at 1550\,nm with wavelength-division multiplexing (WDM).
  Optical filters upstream of the polarization analyzer reject noise from the classical channel and scattered light at 1310\,nm.
  MPC: motorized polarization controller; CIR: circulator; VOA: variable optical attenuator.
  A more detailed description is provided in Fig.~\ref{setup-detailed} under Methods.
  }
\end{figure*}

The QKD system is deployed with the local node (denoted ``Alice'') and the entanglement source co-located within the same laboratory, and the remote node (denoted ``Bob'') at a physically separate location.
The nodes are connected via a deployed fiber link comprising G.652D and G.657A-compatible telecommunication fibers, spanning a total distance of 29.5\,km (the fiber link is characterized in Appendix~\ref{appendix:otdr:semb}).

A simplified schematic of the setup is shown in Fig.~\ref{setup}. The source generates polarization-entangled photon pairs of wavelengths 586\,nm and 1310\,nm via spontaneous parametric down-conversion (SPDC) with the Bell state
\begin{equation}
\ket{\Phi^{+}} = \frac{1}{\sqrt{2}} \left( \ket{HH} + \ket{VV} \right),
\end{equation}
which is shared between Alice and Bob.
The source exhibits a raw visibility of \textgreater\,95\% in both the rectilinear (H/V) and diagonal (D/A) bases,
and a raw heralding efficiency of approximately 8.2\% measured using a Si APD and InGaAs APD.

Utilizing a wavelength-asymmetric pair source provides two distinct advantages over wavelength-degenerate setups:
(1) the intrinsic bandwidth of the entangled photons is narrower due to the smaller wavelength acceptance during the SPDC process~\cite{prakashCollinearBroadbandOptical2008}, allowing for more efficient downstream noise filtering;
(2) highly efficient detectors for the visible wavelength regime can be used to increase the overall heralding efficiency, without need for cryogenic-dependent superconducting nanowire detectors.

The signal photons of wavelength 586\,nm undergo projective measurements locally at Alice in the H/V and D/A bases using four Si APDs (Excelitas SPCM) in a passive basis-choice configuration, denoted as the polarization analyzer in Fig.~\ref{setup}.
Photodetection event timestamping is performed with a time tagger of 4\,ps nominal resolution (S-Fifteen Instruments TDC2), with a total detection rate $s_a = 2.5\times{}10^{6}$\,counts/s and overall dark count rate of $1.0\times10^{3}$\,counts/s.

The corresponding 1310\,nm idler photons are transmitted over the deployed fiber to the remote polarization analyzer at Bob.
Detection is similarly performed using a set of four passively-quenched InGaAs APDs (S-Fifteen Instruments IRSPD1), which have a nominal detection efficiency of 10\%.
The total detection and dark count rates are around $s_b = 1.3\times10^{4}$\,counts/s and $8.1\times10^{3}$\,counts/s, respectively; approximately 60\% of the uncorrelated accidentals are thus attributed to Bob's detectors operating near the dark count regime.

Dispersive contributions from the fiber are minimal, since chromatic dispersion-induced temporal broadening is at most 4\,ps due to the narrow idler bandwidth at the zero-dispersion wavelength~\cite{CorningSMF28Ultra2014}, so timing jitter is dominated by detector optoelectronics (FWHM 300\,ps for InGaAs APD, 350\,ps for Si APD).
The expected polarization mode dispersion of 0.2\,ps is also significantly less than the idler coherence time of 8\,ps.
Convolution of both detector jitters yields an overall timing uncertainty of around 0.5\,ns, so a coincidence window $\delta{}t = 0.75$\,ns is chosen to capture about 90\% of photon pair events~\cite{neumannModelOptimizingQuantum2021}.

The BBM92 protocol itself is executed using the \texttt{qcrypto}~\cite{qcrypto} QKD suite for coincidence matching, error correction, and privacy amplification.
This is wrapped by \texttt{QKDServer}~\cite{qkdserver}, which performs auxiliary QKD operations such as coincidence peak finding and adds process watchdog capabilities.
Detection events are downsampled to 125\,ps resolution and processed in $2^{29}$\,ns (0.537\,s) timing packets to minimize communication overhead.
A block size of $10^{4}$\,bits is used for error estimation and correction utilizing a modified CASCADE/BICONF algorithm~\cite{brassardSecretKeyReconciliationPublic1994a,sugimotoStudySecretKey2000}. %
The resulting secret keys after privacy amplification are fed into \texttt{guardian}~\cite{guardian}, a key management layer that implements a key delivery interface compliant with the ETSI GS QKD 014 specification~\cite{etsi2019014} and with mutual authentication provided by TLS 1.3.

\begin{figure*}
  \centering
  \includegraphics[width=0.9\linewidth]{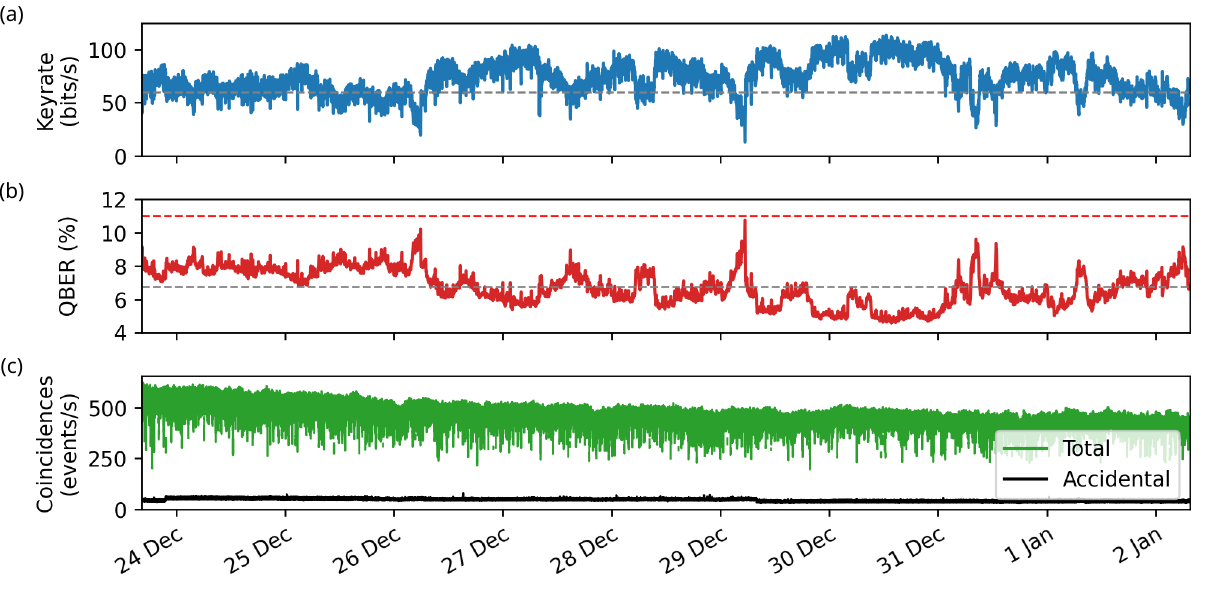}
  \caption{\label{keyrate}
  \textbf{(a)}~Measured secret keyrate during BBM92 QKD running over a consecutive period of 9~days.
  The average keyrate is 60\,bits/s, indicated by a dashed grey line.
  \textbf{(b)}~Corresponding QBER during the same period.
  The mean QBER of 6.7\% and the 11\% theoretical security limit indicated by dashed grey and red lines, respectively.
  \textbf{(c)}~Total and accidental coincidence rates, smoothed with a 10\,s sliding window.
  The average total and accidental coincidence rates are 470 and 46\,events/s, respectively.
  Fluctuations and interruptions in the coincidence rates arise from the occasional loss of timing lock.
  }
\end{figure*}

Over a nine-day QKD deployment, the system achieved an average secret key rate of 60\,bits/s, as shown in Fig.~\ref{keyrate}(a).
The average quantum bit error rate (QBER) during this period was 6.7(1.0)\% from Fig.~\ref{keyrate}(b), and the lowest observed QBER was 4.3\%.
The total and accidental coincidence rates averaged $470(70)$ and $46(11)$\,counts/s, respectively, as shown in Fig.~\ref{keyrate}(c), corresponding to a coincidence-accidental ratio of 10(1).
The estimated accidental rate exceeds the expected uncorrelated background $s_a s_b \delta t = 25$\,counts/s, because the coincidence peak occasionally drifts into the coincidence window used to estimate accidentals during loss of timing lock.

To address detector side-channel vulnerabilities~\cite{ImplementationAttacksQKDa}, we include countermeasures addressing
breakdown flash leakage and wavelength-dependent transmission using spectral filters~\cite{shiBreakdownFlashTelecom2017,liAttackingPracticalQuantumkeydistribution2011},
detector blinding by self-testing~\cite{shenCounteringDetectorManipulation2025},
and timing mismatch by delay compensation~\cite{lamas-linaresBreakingQuantumKey2007}.
Source side-channel vulnerabilities are intrinsically mitigated by the use of entanglement as a resource~\cite{waksSecurityQuantumKey2002a}.

\section{Classical Co-propagation}

An authenticated classical channel is required in QKD for error correction, privacy amplification, and key delivery.
We establish this over the same deployed fiber by wavelength-division multiplexing (WDM); using the 1310\,nm wavelength (O-band) for the quantum channel frees up the lower loss 1550\,nm wavelength (C-band) for the classical channel.

In this configuration, optical noise coupled into Bob's detectors arises from three distinct mechanisms, specifically: (1)~the 1550\,nm carrier itself from both Alice's and Bob's transceivers; (2)~spontaneous emission directly at 1310\,nm from the transceivers (characterization in Appendix~\ref{appendix:osa}); and (3)~spontaneous Raman scattering in fiber from 1550\,nm to 1310\,nm as a result of optical phonon interactions.
Four-wave mixing does not contribute significantly due to chromatic dispersion within C-band as per G.652 and G.657 specifications~\cite{itutg652,itutg657}.

\begin{figure}
  \centering
  \includegraphics[width=\columnwidth]{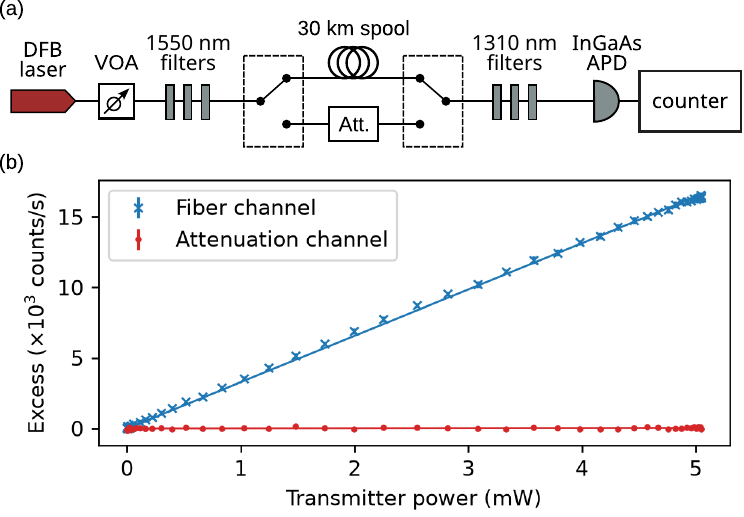}
  \caption{\label{raman}
  \textbf{(a)}~Schematic of setup to estimate anti-Stokes scattering in fiber from 1550\,nm to 1310\,nm.
  The fiber channel is swapped with an attenuation channel of equivalent transmission to measure leakage not attributed to fiber.
  DFB: distributed-feedback laser; VOA: variable optical attenuator; Att.: attenuator.
  \textbf{(b)}~Measurement of InGaAs APD count rates after dark count subtraction, for launch powers of up to 5\,mW into the fiber.
  Lines represent linear fits, with slopes of $3.29(1)\times 10^{3}$ and $6.6(2.5)$\,counts/s/mW for the fiber channel and attenuation-equivalent channel, respectively.
  }
\end{figure}

We quantify the magnitude of forward Raman scattering using the setup shown in Fig.~\ref{raman}(a).
Light from a laser of 1550\,nm wavelength and 2.5\,GHz linewidth is filtered using 1550\,nm bandpass filters to remove spontaneous emission at 1310\,nm, and sent into either a 30\,km G.652 fiber spool or an attenuation-equivalent channel.
The output is then filtered using cascaded 1310\,nm filters, comprising a free-space bandpass filter (Thorlabs FBH1310-12; \textgreater\,$50$\,dB attenuation within 1345--1800\,nm) in combination with a pair of aspheric collimating lenses (Thorlabs C220TMD-C), as well as a 100\,GHz fiber bandpass filter (AFW Technologies BPF-1-1310-L-1-0). The excess counts above the control attenuation channel are therefore attributed to fiber-induced noise.

A linear relationship in count rates with launch power can be seen in Fig.~\ref{raman}(b), which indicates the presence of spontaneous forward Raman scattering at a rate of $3.29(1)\times 10^{3}$\,counts/s/mW.
Leakage of 1550\,nm light through the filters is insignificant.
This also contrasts with spontaneous four-wave mixing, whose photon-pair generation rate scales quadratically with pump power~\cite{linPhotonpairGenerationFourwave2006}.

A sketch of the deployed classical co-propagation architecture is depicted in Fig.~\ref{setup}.
The classical link is established using a pair of 1\,GbE media converters (Transition Networks M/GE-PSW-SFP-01), each equipped with 1.25\,Gbaud SFP 1550\,nm transceivers (Starview International SV-SFP-ZXD6) that implement the 1000BASE-ZX physical layer interface rated for 60\,km fiber length at around 1\,mW nominal optical power.
Both the transmit and receive channels of the transceiver are combined with a circulator (CIR; Thorlabs 6015-3-APC) to create a full-duplex 1\,Gbps connection.

The 1000BASE-ZX interface of the transceivers uses the 8b/10b line code which is DC-balanced~\cite{ieee802_3}, resulting in a relatively stable time-averaged optical power during operation suitable for direct attenuation.
Fine-tuning of the transmitter power with optical attenuators (VOA; Thorlabs V1550F) yields launch powers of 0.19(4)\,mW from Alice and 1.13(2)\,mW from Bob into the deployed fiber.

The remaining scattering noise is then filtered using the same set of 1310\,nm optical filters as in Fig.~\ref{raman}(a).
The overall insertion loss of this filter chain for the quantum channel is approximately 3.4\,dB, with the fiber bandpass filter contributing 2.2\,dB.

The asymmetry between Alice's and Bob's launch powers is intentional: we observe smaller noise contributions from backward Raman scattering as opposed to forward Raman scattering, so minimal attenuation on Bob's transmitter is required.
On the other hand, Alice's transmitter is carefully attenuated to near the threshold launch power needed to sustain the optical connection.
For a launch power of 0.19\,mW, the corresponding noise contribution from forward spontaneous Raman scattering is estimated at 650\,counts/s.

\section{Active polarization and frequency compensation}
\label{section:polfreqcomp}

\begin{figure}
  \centering
  \includegraphics[width=\columnwidth]{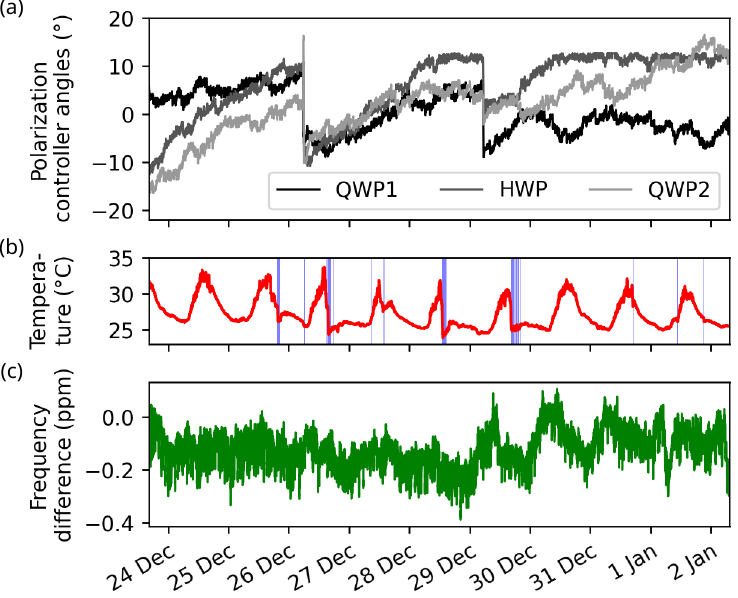}
  \caption{\label{polfreqcorr}
  \textbf{(a)}~Rotation angles of a motorized fiber polarization controller containing a series of three fiber loops in a quarter-half-quarter waveplate (QWP1-HWP-QWP2) configuration.
  Angular variations are centered for visual clarity.
  \textbf{(b)}~Air temperatures (in red) and rainfall periods in 5-minute blocks (in blue) measured at the S50 Clementi automated weather station near the fiber deployment path.
  \textbf{(c)}~Reconstructed frequency difference between Alice and Bob relative to the nominal clock reference frequency, obtained by tracking the drift in timing of the coincidence signal. ppm: parts-per-million ($\times 10^{-6}$).
  }
\end{figure}

Polarization control of the quantum channel is necessary to align the polarization measurement basis on both nodes to obtain correlated measurements.
Temperature fluctuations and mechanical strain along the deployed fiber additionally results in polarization drifts, for which active polarization compensation is required to maintain basis alignment over time.
This is implemented using an inline motorized fiber polarization controller (labelled MPC in Fig.~\ref{setup}; Thorlabs MPC320) with fiber loops in a quarter-half-quarter waveplate (QWP1-HWP-QWP2) configuration.

Initial polarization compensation minimizes the estimated QBER using Nelder-Mead optimization with early termination, which has been shown to be robust against noise~\cite{rochaNelderMeadBasedAlgorithms2024}.
During key generation, polarization measurement outcomes are no longer publicly announced.
Active compensation is then performed by applying stochastic perturbations to the rotation angles of the fiber loops in the controller and monitoring the measured QBER after error correction instead. %
The perturbations are small to avoid large QBER changes that adversely affect key generation rates.

The drift in polarization controller angles is shown in Fig.~\ref{polfreqcorr}(a), indicative of the polarization stability in the deployed fiber assuming ideal polarization compensation.
We observe stability on the order of several hours, consistent with previous QKD demonstrations on deployed fiber in Singapore~\cite{shiStablePolarizationEntanglement2020}.
No clear correlation was apparent with air temperatures and rainfall patterns collected from a nearby weather station~\cite{neaTemperature,neaRainfall}, as indicated in Fig.~\ref{polfreqcorr}(b), since the fibers are located underground and experience minimal external disturbance.

Overall QBER drifts (Fig.~\ref{keyrate}(b)) are attributed to undercompensation of the active polarization compensation algorithm, i.e., conservative perturbation step sizes, which can be mitigated by fine-tuning of the ideal step size.
Polarization-related interruptions occurred twice, first on 26~Dec when the 10\% QBER threshold was exceeded and triggered a full polarization realignment, and again on 28~Dec when the motorized polarization controller hit an actuator limit.

Timing synchronization between the QKD nodes is also necessary to identify photon pair coincidences for key distillation.
We rely on the timing correlations within the photon pairs themselves for timing synchronization to $\sim$ns accuracy~\cite{hoClockSynchronizationRemote2009}, after an initial coarse timing synchronization to $\sim$ms accuracy using Network Time Protocol (NTP)\footnote{While the QKD nodes currently rely on external NTP servers for the coarse synchronization, this dependency can be removed by having one node masquerade as a stratum-1 NTP server.}.
This opens up the use of local clock references with poorer frequency stability on the order of 100\,ns/s,
without dependence on atomic clocks or Global Navigation Satellite System (GNSS) receivers.

The crystal oscillator circuit onboard the time tagger is directly used as the weak frequency reference. We perform active software-based frequency compensation at nominal resolution of 0.23\,ppb to correct for frequency drifts arising from temperature and voltage fluctuations,
effectively syntonizing both Alice's and Bob's time taggers to $\sim$ppb accuracy~\cite{pehClockSynchronizationWeakly2026}. A 35\,ms time constant on the exponential averaging filter is used to suppress noise during coincidence signal tracking.

The instantaneous frequency difference between the time taggers is estimated by tracking drifts in the coincidence timing signal over a 5.36\,s averaging window, shown in Fig.~\ref{polfreqcorr}(c).
The frequency drifts were measured to be normally distributed with a standard deviation of 1.8\,ppb/s, and instantaneous frequency drifts of up to 7.6\,ppb/s were observed to be successfully compensated.

\section{Discussion}

We demonstrated O-band BBM92 QKD with a co-propagating classical channel in C-band over a single 29.5\,km deployed telecommunication fiber.
The system was deployed for 9 days with an average QBER of 6.7\% and secret key rate of 60\,bits/s averaged over the entire run.
Active polarization compensation was implemented to keep QBER low.
The setup used the time taggers' onboard crystal oscillators with active software frequency compensation, without an external frequency reference.

The use of O-band wavelengths for the QKD quantum channel provides distinct advantages when deploying across metropolitan networks with telecommunication infrastructure.
The predominant classically induced noise is spontaneous Raman scattering, and the low scattering amplitude from C-band into the anti-Stokes O-band allows the scattering noise to be filtered out easily with a simple cascaded optical filter chain.
This is highly compatible with the use of commercial off-the-shelf long-reach optical transceivers operating in the C-band, which today support distances of up to around 160\,km.

The current asymmetric wavelength configuration optimizes for overall system detection efficiency, allowing the use of more efficient Si APDs locally at Alice, or even superconducting nanowire detectors if field-deployability is not a concern.
The intrinsically narrow idler bandwidth (120\,GHz) permits narrowband filtering of Raman noise; the idler center wavelength can be temperature-tuned through the SPDC phase-matching condition to match the filter passband.

Our present keyrate of 60\,bits/s is consistent with our previous estimate~\cite{shenDistributingPolarizationEntangled2022} after accounting for several effects, including lower pump power (8.1\,mW) and heralding efficiency (8\%) of the source, additional coupling losses from fiber and free-space coupling, as well as reduced InGaAs APD detection efficiency in order to operate in a lower dark count regime.
Replacing our source with atomic sources that have even narrower $\sim$GHz bandwidth~\cite{craddockAutomatedDistributionPolarizationEntangled2024a} and higher brightness, together with narrower etalon filters on the quantum channel, could reduce the QBER even further, allowing the QKD system to scale more effectively across metropolitan-scale links.

\begin{acknowledgments}
This research was supported by the Quantum Engineering Programme through Grant NRF2021-QEP2-04-P01, the Ministry of Education, and the National Research Foundation, Prime Minister's Office, Singapore.

We would like to acknowledge the National Quantum Safe Network, National Quantum Office for provisioning the deployed fiber and loaning the S-Fifteen Instruments QKD receiver node; NetLink for assistance with fiber patching to Singapore University of Technology and Design (SUTD) and Sembawang Central Office; S-Fifteen Instruments for the equipment support; Future Communications Connectivity Lab (FCCLab), SUTD for hosting the initial QKD trial over 50\,km deployed fiber.
\end{acknowledgments}

\bibliography{bibliography.bib}

\begin{thebibliography}{42}%
\makeatletter
\providecommand \@ifxundefined [1]{%
 \@ifx{#1\undefined}
}%
\providecommand \@ifnum [1]{%
 \ifnum #1\expandafter \@firstoftwo
 \else \expandafter \@secondoftwo
 \fi
}%
\providecommand \@ifx [1]{%
 \ifx #1\expandafter \@firstoftwo
 \else \expandafter \@secondoftwo
 \fi
}%
\providecommand \natexlab [1]{#1}%
\providecommand \enquote  [1]{``#1''}%
\providecommand \bibnamefont  [1]{#1}%
\providecommand \bibfnamefont [1]{#1}%
\providecommand \citenamefont [1]{#1}%
\providecommand \href@noop [0]{\@secondoftwo}%
\providecommand \href [0]{\begingroup \@sanitize@url \@href}%
\providecommand \@href[1]{\@@startlink{#1}\@@href}%
\providecommand \@@href[1]{\endgroup#1\@@endlink}%
\providecommand \@sanitize@url [0]{\catcode `\\12\catcode `\$12\catcode
  `\&12\catcode `\#12\catcode `\^12\catcode `\_12\catcode `\%12\relax}%
\providecommand \@@startlink[1]{}%
\providecommand \@@endlink[0]{}%
\providecommand \url  [0]{\begingroup\@sanitize@url \@url }%
\providecommand \@url [1]{\endgroup\@href {#1}{\urlprefix }}%
\providecommand \urlprefix  [0]{URL }%
\providecommand \Eprint [0]{\href }%
\providecommand \doibase [0]{https://doi.org/}%
\providecommand \selectlanguage [0]{\@gobble}%
\providecommand \bibinfo  [0]{\@secondoftwo}%
\providecommand \bibfield  [0]{\@secondoftwo}%
\providecommand \translation [1]{[#1]}%
\providecommand \BibitemOpen [0]{}%
\providecommand \bibitemStop [0]{}%
\providecommand \bibitemNoStop [0]{.\EOS\space}%
\providecommand \EOS [0]{\spacefactor3000\relax}%
\providecommand \BibitemShut  [1]{\csname bibitem#1\endcsname}%
\let\auto@bib@innerbib\@empty
\bibitem [{\citenamefont {Scarani}\ \emph {et~al.}(2009)\citenamefont
  {Scarani}, \citenamefont {{Bechmann-Pasquinucci}}, \citenamefont {Cerf},
  \citenamefont {Du{\v s}ek}, \citenamefont {L{\"u}tkenhaus},\ and\
  \citenamefont {Peev}}]{scaraniSecurityPracticalQuantum2009a}%
  \BibitemOpen
  \bibfield  {author} {\bibinfo {author} {\bibfnamefont {V.}~\bibnamefont
  {Scarani}}, \bibinfo {author} {\bibfnamefont {H.}~\bibnamefont
  {{Bechmann-Pasquinucci}}}, \bibinfo {author} {\bibfnamefont {N.~J.}\
  \bibnamefont {Cerf}}, \bibinfo {author} {\bibfnamefont {M.}~\bibnamefont
  {Du{\v s}ek}}, \bibinfo {author} {\bibfnamefont {N.}~\bibnamefont
  {L{\"u}tkenhaus}},\ and\ \bibinfo {author} {\bibfnamefont {M.}~\bibnamefont
  {Peev}},\ }\bibfield  {title} {\bibinfo {title} {The security of practical
  quantum key distribution},\ }\href
  {https://doi.org/10.1103/RevModPhys.81.1301} {\bibfield  {journal} {\bibinfo
  {journal} {Reviews of Modern Physics}\ }\textbf {\bibinfo {volume} {81}},\
  \bibinfo {pages} {1301} (\bibinfo {year} {2009})}\BibitemShut {NoStop}%
\bibitem [{\citenamefont {Bennett}\ and\ \citenamefont
  {Brassard}(1984)}]{bennettQuantumCryptographyPublic1984}%
  \BibitemOpen
  \bibfield  {author} {\bibinfo {author} {\bibfnamefont {C.~H.}\ \bibnamefont
  {Bennett}}\ and\ \bibinfo {author} {\bibfnamefont {G.}~\bibnamefont
  {Brassard}},\ }\bibfield  {title} {\bibinfo {title} {Quantum cryptography:
  {{Public}} key distribution and coin tossing},\ }\href
  {https://doi.org/10.1016/j.tcs.2014.05.025} {\bibfield  {journal} {\bibinfo
  {journal} {Theoretical Computer Science}\ }\textbf {\bibinfo {volume}
  {560}},\ \bibinfo {pages} {7} (\bibinfo {year} {1984})},\ \Eprint
  {https://arxiv.org/abs/2003.06557} {arxiv:2003.06557} \BibitemShut {NoStop}%
\bibitem [{\citenamefont {Bennett}\ \emph {et~al.}(1992)\citenamefont
  {Bennett}, \citenamefont {Brassard},\ and\ \citenamefont
  {Mermin}}]{bennettQuantumCryptographyBell1992}%
  \BibitemOpen
  \bibfield  {author} {\bibinfo {author} {\bibfnamefont {C.~H.}\ \bibnamefont
  {Bennett}}, \bibinfo {author} {\bibfnamefont {G.}~\bibnamefont {Brassard}},\
  and\ \bibinfo {author} {\bibfnamefont {N.~D.}\ \bibnamefont {Mermin}},\
  }\bibfield  {title} {\bibinfo {title} {Quantum cryptography without
  {{Bell}}'s theorem},\ }\href {https://doi.org/10.1103/PhysRevLett.68.557}
  {\bibfield  {journal} {\bibinfo  {journal} {Physical Review Letters}\
  }\textbf {\bibinfo {volume} {68}},\ \bibinfo {pages} {557} (\bibinfo {year}
  {1992})}\BibitemShut {NoStop}%
\bibitem [{\citenamefont {Waks}\ \emph {et~al.}(2002)\citenamefont {Waks},
  \citenamefont {Zeevi},\ and\ \citenamefont
  {Yamamoto}}]{waksSecurityQuantumKey2002a}%
  \BibitemOpen
  \bibfield  {author} {\bibinfo {author} {\bibfnamefont {E.}~\bibnamefont
  {Waks}}, \bibinfo {author} {\bibfnamefont {A.}~\bibnamefont {Zeevi}},\ and\
  \bibinfo {author} {\bibfnamefont {Y.}~\bibnamefont {Yamamoto}},\ }\bibfield
  {title} {\bibinfo {title} {Security of quantum key distribution with
  entangled photons against individual attacks},\ }\href
  {https://doi.org/10.1103/PhysRevA.65.052310} {\bibfield  {journal} {\bibinfo
  {journal} {Physical Review A}\ }\textbf {\bibinfo {volume} {65}},\ \bibinfo
  {pages} {052310} (\bibinfo {year} {2002})}\BibitemShut {NoStop}%
\bibitem [{\citenamefont {Treiber}\ \emph {et~al.}(2009)\citenamefont
  {Treiber}, \citenamefont {Poppe}, \citenamefont {Hentschel}, \citenamefont
  {Ferrini}, \citenamefont {Lor{\"u}nser}, \citenamefont {Querasser},
  \citenamefont {Matyus}, \citenamefont {H{\"u}bel},\ and\ \citenamefont
  {Zeilinger}}]{treiberFullyAutomatedEntanglementbased2009}%
  \BibitemOpen
  \bibfield  {author} {\bibinfo {author} {\bibfnamefont {A.}~\bibnamefont
  {Treiber}}, \bibinfo {author} {\bibfnamefont {A.}~\bibnamefont {Poppe}},
  \bibinfo {author} {\bibfnamefont {M.}~\bibnamefont {Hentschel}}, \bibinfo
  {author} {\bibfnamefont {D.}~\bibnamefont {Ferrini}}, \bibinfo {author}
  {\bibfnamefont {T.}~\bibnamefont {Lor{\"u}nser}}, \bibinfo {author}
  {\bibfnamefont {E.}~\bibnamefont {Querasser}}, \bibinfo {author}
  {\bibfnamefont {T.}~\bibnamefont {Matyus}}, \bibinfo {author} {\bibfnamefont
  {H.}~\bibnamefont {H{\"u}bel}},\ and\ \bibinfo {author} {\bibfnamefont
  {A.}~\bibnamefont {Zeilinger}},\ }\bibfield  {title} {\bibinfo {title} {Fully
  automated entanglement-based quantum cryptography system for telecom fiber
  networks},\ }\href {https://doi.org/10.1088/1367-2630/11/4/045013} {\bibfield
   {journal} {\bibinfo  {journal} {New Journal of Physics}\ }\textbf {\bibinfo
  {volume} {11}},\ \bibinfo {pages} {045013} (\bibinfo {year} {2009})},\
  \Eprint {https://arxiv.org/abs/0901.2725} {arxiv:0901.2725} \BibitemShut
  {NoStop}%
\bibitem [{\citenamefont {Wengerowsky}\ \emph {et~al.}(2019)\citenamefont
  {Wengerowsky}, \citenamefont {Joshi}, \citenamefont {Steinlechner},
  \citenamefont {Zichi}, \citenamefont {Dobrovolskiy}, \citenamefont {{van der
  Molen}}, \citenamefont {Los}, \citenamefont {Zwiller}, \citenamefont
  {Versteegh}, \citenamefont {Mura}, \citenamefont {Calonico}, \citenamefont
  {Inguscio}, \citenamefont {H{\"u}bel}, \citenamefont {Bo}, \citenamefont
  {Scheidl}, \citenamefont {Zeilinger}, \citenamefont {Xuereb},\ and\
  \citenamefont {Ursin}}]{wengerowskyEntanglementDistribution96kmlong2019}%
  \BibitemOpen
  \bibfield  {author} {\bibinfo {author} {\bibfnamefont {S.}~\bibnamefont
  {Wengerowsky}}, \bibinfo {author} {\bibfnamefont {S.~K.}\ \bibnamefont
  {Joshi}}, \bibinfo {author} {\bibfnamefont {F.}~\bibnamefont {Steinlechner}},
  \bibinfo {author} {\bibfnamefont {J.~R.}\ \bibnamefont {Zichi}}, \bibinfo
  {author} {\bibfnamefont {S.~M.}\ \bibnamefont {Dobrovolskiy}}, \bibinfo
  {author} {\bibfnamefont {R.}~\bibnamefont {{van der Molen}}}, \bibinfo
  {author} {\bibfnamefont {J.~W.~N.}\ \bibnamefont {Los}}, \bibinfo {author}
  {\bibfnamefont {V.}~\bibnamefont {Zwiller}}, \bibinfo {author} {\bibfnamefont
  {M.~A.~M.}\ \bibnamefont {Versteegh}}, \bibinfo {author} {\bibfnamefont
  {A.}~\bibnamefont {Mura}}, \bibinfo {author} {\bibfnamefont {D.}~\bibnamefont
  {Calonico}}, \bibinfo {author} {\bibfnamefont {M.}~\bibnamefont {Inguscio}},
  \bibinfo {author} {\bibfnamefont {H.}~\bibnamefont {H{\"u}bel}}, \bibinfo
  {author} {\bibfnamefont {L.}~\bibnamefont {Bo}}, \bibinfo {author}
  {\bibfnamefont {T.}~\bibnamefont {Scheidl}}, \bibinfo {author} {\bibfnamefont
  {A.}~\bibnamefont {Zeilinger}}, \bibinfo {author} {\bibfnamefont
  {A.}~\bibnamefont {Xuereb}},\ and\ \bibinfo {author} {\bibfnamefont
  {R.}~\bibnamefont {Ursin}},\ }\bibfield  {title} {\bibinfo {title}
  {Entanglement distribution over a 96-km-long submarine optical fiber},\
  }\href {https://doi.org/10.1073/pnas.1818752116} {\bibfield  {journal}
  {\bibinfo  {journal} {Proceedings of the National Academy of Sciences}\
  }\textbf {\bibinfo {volume} {116}},\ \bibinfo {pages} {6684} (\bibinfo {year}
  {2019})}\BibitemShut {NoStop}%
\bibitem [{\citenamefont {Neumann}\ \emph {et~al.}(2022)\citenamefont
  {Neumann}, \citenamefont {Buchner}, \citenamefont {Bulla}, \citenamefont
  {Bohmann},\ and\ \citenamefont
  {Ursin}}]{neumannContinuousEntanglementDistribution2022a}%
  \BibitemOpen
  \bibfield  {author} {\bibinfo {author} {\bibfnamefont {S.~P.}\ \bibnamefont
  {Neumann}}, \bibinfo {author} {\bibfnamefont {A.}~\bibnamefont {Buchner}},
  \bibinfo {author} {\bibfnamefont {L.}~\bibnamefont {Bulla}}, \bibinfo
  {author} {\bibfnamefont {M.}~\bibnamefont {Bohmann}},\ and\ \bibinfo {author}
  {\bibfnamefont {R.}~\bibnamefont {Ursin}},\ }\bibfield  {title} {\bibinfo
  {title} {Continuous entanglement distribution over a transnational 248 km
  fiber link},\ }\href {https://doi.org/10.1038/s41467-022-33919-0} {\bibfield
  {journal} {\bibinfo  {journal} {Nature Communications}\ }\textbf {\bibinfo
  {volume} {13}},\ \bibinfo {pages} {6134} (\bibinfo {year}
  {2022})}\BibitemShut {NoStop}%
\bibitem [{\citenamefont {Clark}\ \emph {et~al.}(2025)\citenamefont {Clark},
  \citenamefont {Alia}, \citenamefont {Bahrani}, \citenamefont {Jasion},
  \citenamefont {Sakr}, \citenamefont {Petropoulos}, \citenamefont {Poletti},
  \citenamefont {Kanellos}, \citenamefont {Rarity}, \citenamefont {Nejabati}
  \emph {et~al.}}]{clark2025coexistence}%
  \BibitemOpen
  \bibfield  {author} {\bibinfo {author} {\bibfnamefont {M.~J.}\ \bibnamefont
  {Clark}}, \bibinfo {author} {\bibfnamefont {O.}~\bibnamefont {Alia}},
  \bibinfo {author} {\bibfnamefont {S.}~\bibnamefont {Bahrani}}, \bibinfo
  {author} {\bibfnamefont {G.~T.}\ \bibnamefont {Jasion}}, \bibinfo {author}
  {\bibfnamefont {H.}~\bibnamefont {Sakr}}, \bibinfo {author} {\bibfnamefont
  {P.}~\bibnamefont {Petropoulos}}, \bibinfo {author} {\bibfnamefont
  {F.}~\bibnamefont {Poletti}}, \bibinfo {author} {\bibfnamefont {G.~T.}\
  \bibnamefont {Kanellos}}, \bibinfo {author} {\bibfnamefont {J.}~\bibnamefont
  {Rarity}}, \bibinfo {author} {\bibfnamefont {R.}~\bibnamefont {Nejabati}},
  \emph {et~al.},\ }\bibfield  {title} {\bibinfo {title} {Coexistence of
  entanglement-based quantum channels with dwdm classical channels over hollow
  core fibre in a four node quantum communication network},\ }\href@noop {}
  {\bibfield  {journal} {\bibinfo  {journal} {npj Quantum Information}\
  }\textbf {\bibinfo {volume} {11}},\ \bibinfo {pages} {181} (\bibinfo {year}
  {2025})}\BibitemShut {NoStop}%
\bibitem [{\citenamefont {Smith}(1972)}]{smithOpticalPowerHandling1972}%
  \BibitemOpen
  \bibfield  {author} {\bibinfo {author} {\bibfnamefont {R.~G.}\ \bibnamefont
  {Smith}},\ }\bibfield  {title} {\bibinfo {title} {Optical {{Power Handling
  Capacity}} of {{Low Loss Optical Fibers}} as {{Determined}} by {{Stimulated
  Raman}} and {{Brillouin Scattering}}},\ }\href
  {https://doi.org/10.1364/AO.11.002489} {\bibfield  {journal} {\bibinfo
  {journal} {Applied Optics}\ }\textbf {\bibinfo {volume} {11}},\ \bibinfo
  {pages} {2489} (\bibinfo {year} {1972})}\BibitemShut {NoStop}%
\bibitem [{\citenamefont {AuYeung}\ and\ \citenamefont
  {Yariv}(1978)}]{auyeungSpontaneousStimulatedRaman1978}%
  \BibitemOpen
  \bibfield  {author} {\bibinfo {author} {\bibfnamefont {J.}~\bibnamefont
  {AuYeung}}\ and\ \bibinfo {author} {\bibfnamefont {A.}~\bibnamefont
  {Yariv}},\ }\bibfield  {title} {\bibinfo {title} {Spontaneous and stimulated
  {{Raman}} scattering in long low loss fibers},\ }\href
  {https://doi.org/10.1109/JQE.1978.1069797} {\bibfield  {journal} {\bibinfo
  {journal} {IEEE Journal of Quantum Electronics}\ }\textbf {\bibinfo {volume}
  {14}},\ \bibinfo {pages} {347} (\bibinfo {year} {1978})}\BibitemShut
  {NoStop}%
\bibitem [{\citenamefont {Fan}\ \emph {et~al.}(2023)\citenamefont {Fan},
  \citenamefont {Luo}, \citenamefont {Zhang}, \citenamefont {Li}, \citenamefont
  {Liu}, \citenamefont {Wang}, \citenamefont {Zhang}, \citenamefont {Deng},
  \citenamefont {Wang}, \citenamefont {Song} \emph {et~al.}}]{fan2023energy}%
  \BibitemOpen
  \bibfield  {author} {\bibinfo {author} {\bibfnamefont {Y.-R.}\ \bibnamefont
  {Fan}}, \bibinfo {author} {\bibfnamefont {Y.}~\bibnamefont {Luo}}, \bibinfo
  {author} {\bibfnamefont {Z.-C.}\ \bibnamefont {Zhang}}, \bibinfo {author}
  {\bibfnamefont {Y.-B.}\ \bibnamefont {Li}}, \bibinfo {author} {\bibfnamefont
  {S.}~\bibnamefont {Liu}}, \bibinfo {author} {\bibfnamefont {D.}~\bibnamefont
  {Wang}}, \bibinfo {author} {\bibfnamefont {D.-C.}\ \bibnamefont {Zhang}},
  \bibinfo {author} {\bibfnamefont {G.-W.}\ \bibnamefont {Deng}}, \bibinfo
  {author} {\bibfnamefont {Y.}~\bibnamefont {Wang}}, \bibinfo {author}
  {\bibfnamefont {H.-Z.}\ \bibnamefont {Song}}, \emph {et~al.},\ }\bibfield
  {title} {\bibinfo {title} {Energy-time entanglement coexisting with
  fiber-optical communication in the telecom c band},\ }\href@noop {}
  {\bibfield  {journal} {\bibinfo  {journal} {Physical Review A}\ }\textbf
  {\bibinfo {volume} {108}},\ \bibinfo {pages} {L020601} (\bibinfo {year}
  {2023})}\BibitemShut {NoStop}%
\bibitem [{\citenamefont {Sanz}\ \emph {et~al.}(2025)\citenamefont {Sanz},
  \citenamefont {Atutxa}, \citenamefont {Franco}, \citenamefont {Astorga},\
  and\ \citenamefont {Jacob}}]{sanz2025adapting}%
  \BibitemOpen
  \bibfield  {author} {\bibinfo {author} {\bibfnamefont {A.}~\bibnamefont
  {Sanz}}, \bibinfo {author} {\bibfnamefont {A.}~\bibnamefont {Atutxa}},
  \bibinfo {author} {\bibfnamefont {D.}~\bibnamefont {Franco}}, \bibinfo
  {author} {\bibfnamefont {J.}~\bibnamefont {Astorga}},\ and\ \bibinfo {author}
  {\bibfnamefont {E.}~\bibnamefont {Jacob}},\ }\bibfield  {title} {\bibinfo
  {title} {Adapting communication networks to the quantum safe era: lessons
  learned in the coexistence of polarization-entangled qkd and classical
  channels},\ }in\ \href@noop {} {\emph {\bibinfo {booktitle} {2025
  International Conference on Quantum Communications, Networking, and Computing
  (QCNC)}}}\ (\bibinfo {organization} {IEEE},\ \bibinfo {year} {2025})\ pp.\
  \bibinfo {pages} {110--116}\BibitemShut {NoStop}%
\bibitem [{\citenamefont {{International Telecommunication Union,
  Telecommunication Standardization Sector
  (ITU-T)}}(2024{\natexlab{a}})}]{itutg652}%
  \BibitemOpen
  \bibfield  {author} {\bibinfo {author} {\bibnamefont {{International
  Telecommunication Union, Telecommunication Standardization Sector
  (ITU-T)}}},\ }\href@noop {} {\emph {\bibinfo {title} {{ITU-T G.652.
  Characteristics of a single-mode optical fibre and cable}}}},\ \bibinfo
  {type} {Tech. Rep.}\ (\bibinfo  {institution} {{Geneva: International
  Telecommunication Union}},\ \bibinfo {year} {2024})\BibitemShut {NoStop}%
\bibitem [{\citenamefont {{International Telecommunication Union,
  Telecommunication Standardization Sector
  (ITU-T)}}(2024{\natexlab{b}})}]{itutg657}%
  \BibitemOpen
  \bibfield  {author} {\bibinfo {author} {\bibnamefont {{International
  Telecommunication Union, Telecommunication Standardization Sector
  (ITU-T)}}},\ }\href@noop {} {\emph {\bibinfo {title} {{ITU-T G.657.
  Characteristics of a bending-loss insensitive single-mode optical fibre and
  cable}}}},\ \bibinfo {type} {Tech. Rep.}\ (\bibinfo  {institution} {{Geneva:
  International Telecommunication Union}},\ \bibinfo {year} {2024})\BibitemShut
  {NoStop}%
\bibitem [{\citenamefont {Townsend}(1997)}]{townsend1997simultaneous}%
  \BibitemOpen
  \bibfield  {author} {\bibinfo {author} {\bibfnamefont {P.~D.}\ \bibnamefont
  {Townsend}},\ }\bibfield  {title} {\bibinfo {title} {Simultaneous quantum
  cryptographic key distribution and conventional data transmission over
  installed fibre using wavelength-division multiplexing},\ }\href@noop {}
  {\bibfield  {journal} {\bibinfo  {journal} {Electronics Letters}\ }\textbf
  {\bibinfo {volume} {33}},\ \bibinfo {pages} {188} (\bibinfo {year}
  {1997})}\BibitemShut {NoStop}%
\bibitem [{\citenamefont {{International Telecommunication Union,
  Telecommunication Standardization Sector (ITU-T)}}(2025)}]{itutg698}%
  \BibitemOpen
  \bibfield  {author} {\bibinfo {author} {\bibnamefont {{International
  Telecommunication Union, Telecommunication Standardization Sector
  (ITU-T)}}},\ }\href@noop {} {\emph {\bibinfo {title} {{ITU-T G.698.4.
  Multichannel bi-direction DWDM applications with port agnostic single-channel
  optical interfaces}}}},\ \bibinfo {type} {Tech. Rep.}\ (\bibinfo
  {institution} {{Geneva: International Telecommunication Union}},\ \bibinfo
  {year} {2025})\BibitemShut {NoStop}%
\bibitem [{\citenamefont {Singh}\ \emph {et~al.}(2007)\citenamefont {Singh},
  \citenamefont {Gangwar},\ and\ \citenamefont
  {Singh}}]{singhNONLINEARSCATTERINGEFFECTS2007}%
  \BibitemOpen
  \bibfield  {author} {\bibinfo {author} {\bibfnamefont {S.~P.}\ \bibnamefont
  {Singh}}, \bibinfo {author} {\bibfnamefont {R.}~\bibnamefont {Gangwar}},\
  and\ \bibinfo {author} {\bibfnamefont {N.}~\bibnamefont {Singh}},\ }\bibfield
   {title} {\bibinfo {title} {{{NONLINEAR SCATTERING EFFECTS IN OPTICAL
  FIBERS}}},\ }\href {https://doi.org/10.2528/PIER07051102} {\bibfield
  {journal} {\bibinfo  {journal} {Progress In Electromagnetics Research}\
  }\textbf {\bibinfo {volume} {74}},\ \bibinfo {pages} {379} (\bibinfo {year}
  {2007})}\BibitemShut {NoStop}%
\bibitem [{\citenamefont {Shen}\ \emph {et~al.}(2022)\citenamefont {Shen},
  \citenamefont {Chow}, \citenamefont {Peh}, \citenamefont {Yeo}, \citenamefont
  {Tan},\ and\ \citenamefont
  {Kurtsiefer}}]{shenDistributingPolarizationEntangled2022}%
  \BibitemOpen
  \bibfield  {author} {\bibinfo {author} {\bibfnamefont {L.}~\bibnamefont
  {Shen}}, \bibinfo {author} {\bibfnamefont {C.~H.}\ \bibnamefont {Chow}},
  \bibinfo {author} {\bibfnamefont {J.~Y.~X.}\ \bibnamefont {Peh}}, \bibinfo
  {author} {\bibfnamefont {X.~J.}\ \bibnamefont {Yeo}}, \bibinfo {author}
  {\bibfnamefont {P.~K.}\ \bibnamefont {Tan}},\ and\ \bibinfo {author}
  {\bibfnamefont {C.}~\bibnamefont {Kurtsiefer}},\ }\bibfield  {title}
  {\bibinfo {title} {Distributing {{Polarization Entangled Photon Pairs}} with
  {{High Rate}} over {{Long Distance}} through {{Standard Telecommunication
  Fiber}}},\ }\href {https://doi.org/10.1103/PhysRevApplied.18.044075}
  {\bibfield  {journal} {\bibinfo  {journal} {Physical Review Applied}\
  }\textbf {\bibinfo {volume} {18}},\ \bibinfo {pages} {044075} (\bibinfo
  {year} {2022})},\ \Eprint {https://arxiv.org/abs/2204.10571}
  {arxiv:2204.10571 [quant-ph]} \BibitemShut {NoStop}%
\bibitem [{\citenamefont {Prakash}\ \emph {et~al.}(2008)\citenamefont
  {Prakash}, \citenamefont {Lim}, \citenamefont {Kim}, \citenamefont
  {Pandiyan}, \citenamefont {Cha},\ and\ \citenamefont
  {Rhee}}]{prakashCollinearBroadbandOptical2008}%
  \BibitemOpen
  \bibfield  {author} {\bibinfo {author} {\bibfnamefont {O.}~\bibnamefont
  {Prakash}}, \bibinfo {author} {\bibfnamefont {H.-H.}\ \bibnamefont {Lim}},
  \bibinfo {author} {\bibfnamefont {B.-J.}\ \bibnamefont {Kim}}, \bibinfo
  {author} {\bibfnamefont {K.}~\bibnamefont {Pandiyan}}, \bibinfo {author}
  {\bibfnamefont {M.}~\bibnamefont {Cha}},\ and\ \bibinfo {author}
  {\bibfnamefont {B.~K.}\ \bibnamefont {Rhee}},\ }\bibfield  {title} {\bibinfo
  {title} {Collinear broadband optical parametric generation in periodically
  poled lithium niobate crystals by group velocity matching},\ }\href
  {https://doi.org/10.1007/s00340-008-3140-1} {\bibfield  {journal} {\bibinfo
  {journal} {Applied Physics B}\ }\textbf {\bibinfo {volume} {92}},\ \bibinfo
  {pages} {535} (\bibinfo {year} {2008})}\BibitemShut {NoStop}%
\bibitem [{Cor(2014)}]{CorningSMF28Ultra2014}%
  \BibitemOpen
  \href@noop {} {\emph {\bibinfo {title} {{{Corning}}{\textregistered}
  {{SMF-28}}{\textregistered} {{Ultra Optical Fiber}}}}},\ \bibinfo {type}
  {Tech. Rep.}\ \bibinfo {number} {PI1424}\ (\bibinfo  {institution} {{Corning
  Inc.}},\ \bibinfo {year} {2014})\BibitemShut {NoStop}%
\bibitem [{\citenamefont {Neumann}\ \emph {et~al.}(2021)\citenamefont
  {Neumann}, \citenamefont {Scheidl}, \citenamefont {Selimovic}, \citenamefont
  {Pivoluska}, \citenamefont {Liu}, \citenamefont {Bohmann},\ and\
  \citenamefont {Ursin}}]{neumannModelOptimizingQuantum2021}%
  \BibitemOpen
  \bibfield  {author} {\bibinfo {author} {\bibfnamefont {S.~P.}\ \bibnamefont
  {Neumann}}, \bibinfo {author} {\bibfnamefont {T.}~\bibnamefont {Scheidl}},
  \bibinfo {author} {\bibfnamefont {M.}~\bibnamefont {Selimovic}}, \bibinfo
  {author} {\bibfnamefont {M.}~\bibnamefont {Pivoluska}}, \bibinfo {author}
  {\bibfnamefont {B.}~\bibnamefont {Liu}}, \bibinfo {author} {\bibfnamefont
  {M.}~\bibnamefont {Bohmann}},\ and\ \bibinfo {author} {\bibfnamefont
  {R.}~\bibnamefont {Ursin}},\ }\bibfield  {title} {\bibinfo {title} {Model for
  optimizing quantum key distribution with continuous-wave pumped
  entangled-photon sources},\ }\href
  {https://doi.org/10.1103/PhysRevA.104.022406} {\bibfield  {journal} {\bibinfo
   {journal} {Physical Review A}\ }\textbf {\bibinfo {volume} {104}},\ \bibinfo
  {pages} {022406} (\bibinfo {year} {2021})}\BibitemShut {NoStop}%
\bibitem [{\citenamefont {Kurtsiefer}\ \emph {et~al.}(2023)\citenamefont
  {Kurtsiefer}, \citenamefont {Seidler},\ and\ \citenamefont
  {Aljunid}}]{qcrypto}%
  \BibitemOpen
  \bibfield  {author} {\bibinfo {author} {\bibfnamefont {C.}~\bibnamefont
  {Kurtsiefer}}, \bibinfo {author} {\bibfnamefont {M.}~\bibnamefont
  {Seidler}},\ and\ \bibinfo {author} {\bibfnamefont {S.~A.}\ \bibnamefont
  {Aljunid}},\ }\href {https://github.com/s-fifteen-instruments/qcrypto}
  {\bibinfo {title} {qcrypto}},\ \bibinfo {howpublished}
  {\url{https://github.com/s-fifteen-instruments/qcrypto}} (\bibinfo {year}
  {2023})\BibitemShut {NoStop}%
\bibitem [{\citenamefont {Seidler}\ \emph {et~al.}(2025)\citenamefont
  {Seidler}, \citenamefont {Aljunid},\ and\ \citenamefont {Peh}}]{qkdserver}%
  \BibitemOpen
  \bibfield  {author} {\bibinfo {author} {\bibfnamefont {M.}~\bibnamefont
  {Seidler}}, \bibinfo {author} {\bibfnamefont {S.~A.}\ \bibnamefont
  {Aljunid}},\ and\ \bibinfo {author} {\bibfnamefont {J.~Y.~X.}\ \bibnamefont
  {Peh}},\ }\href {https://github.com/s-fifteen-instruments/QKDServer}
  {\bibinfo {title} {Qkdserver}},\ \bibinfo {howpublished}
  {\url{https://github.com/s-fifteen-instruments/QKDServer}} (\bibinfo {year}
  {2025})\BibitemShut {NoStop}%
\bibitem [{\citenamefont {Brassard}\ and\ \citenamefont
  {Salvail}(1994)}]{brassardSecretKeyReconciliationPublic1994a}%
  \BibitemOpen
  \bibfield  {author} {\bibinfo {author} {\bibfnamefont {G.}~\bibnamefont
  {Brassard}}\ and\ \bibinfo {author} {\bibfnamefont {L.}~\bibnamefont
  {Salvail}},\ }\bibfield  {title} {\bibinfo {title} {Secret-{{Key
  Reconciliation}} by {{Public Discussion}}},\ }in\ \href
  {https://doi.org/10.1007/3-540-48285-7_35} {\emph {\bibinfo {booktitle}
  {Advances in {{Cryptology}} {\textemdash} {{EUROCRYPT}} '93}}},\ Vol.\
  \bibinfo {volume} {765},\ \bibinfo {editor} {edited by\ \bibinfo {editor}
  {\bibfnamefont {T.}~\bibnamefont {Helleseth}}}\ (\bibinfo  {publisher}
  {{Springer Berlin Heidelberg}},\ \bibinfo {address} {{Berlin, Heidelberg}},\
  \bibinfo {year} {1994})\ pp.\ \bibinfo {pages} {410--423}\BibitemShut
  {NoStop}%
\bibitem [{\citenamefont {Sugimoto}\ and\ \citenamefont
  {Yamazaki}(2000)}]{sugimotoStudySecretKey2000}%
  \BibitemOpen
  \bibfield  {author} {\bibinfo {author} {\bibfnamefont {T.}~\bibnamefont
  {Sugimoto}}\ and\ \bibinfo {author} {\bibfnamefont {K.}~\bibnamefont
  {Yamazaki}},\ }\bibfield  {title} {\bibinfo {title} {A {{Study}} on {{Secret
  Key Reconciliation Protocol}}},\ }\href@noop {} {\bibfield  {journal}
  {\bibinfo  {journal} {IEICE TRANSACTIONS on Fundamentals of Electronics,
  Communications and Computer Sciences}\ }\textbf {\bibinfo {volume} {E83-A}},\
  \bibinfo {pages} {1987} (\bibinfo {year} {2000})}\BibitemShut {NoStop}%
\bibitem [{\citenamefont {Proctor}\ \emph {et~al.}(2023)\citenamefont
  {Proctor}, \citenamefont {Aljunid},\ and\ \citenamefont {Peh}}]{guardian}%
  \BibitemOpen
  \bibfield  {author} {\bibinfo {author} {\bibfnamefont {C.}~\bibnamefont
  {Proctor}}, \bibinfo {author} {\bibfnamefont {S.~A.}\ \bibnamefont
  {Aljunid}},\ and\ \bibinfo {author} {\bibfnamefont {J.~Y.~X.}\ \bibnamefont
  {Peh}},\ }\href {https://github.com/s-fifteen-instruments/guardian} {\bibinfo
  {title} {guardian}},\ \bibinfo {howpublished}
  {\url{https://github.com/s-fifteen-instruments/guardian}} (\bibinfo {year}
  {2023})\BibitemShut {NoStop}%
\bibitem [{\citenamefont {{European Telecommunications Standards Institute
  (ETSI), Industry Specification Groups (ISG)}}(2019)}]{etsi2019014}%
  \BibitemOpen
  \bibfield  {author} {\bibinfo {author} {\bibnamefont {{European
  Telecommunications Standards Institute (ETSI), Industry Specification Groups
  (ISG)}}},\ }\href@noop {} {\bibinfo {title} {{ETSI GS QKD 014. Quantum Key
  Distribution (QKD); Protocol and data format of REST-based key delivery API,
  Group Specification v1.1.1}}} (\bibinfo {year} {2019})\BibitemShut {NoStop}%
\bibitem [{\citenamefont {{Bundesamt für Sicherheit in der Informationstechnik
  (BSI)}}(2023)}]{ImplementationAttacksQKDa}%
  \BibitemOpen
  \bibfield  {author} {\bibinfo {author} {\bibnamefont {{Bundesamt für
  Sicherheit in der Informationstechnik (BSI)}}},\ }\href@noop {} {\bibinfo
  {title} {Implementation {{Attacks}} against {{QKD Systems}}}} (\bibinfo
  {year} {2023})\BibitemShut {NoStop}%
\bibitem [{\citenamefont {Shi}\ \emph {et~al.}(2017)\citenamefont {Shi},
  \citenamefont {Lim}, \citenamefont {Poh}, \citenamefont {Tan}, \citenamefont
  {Tan}, \citenamefont {Ling},\ and\ \citenamefont
  {Kurtsiefer}}]{shiBreakdownFlashTelecom2017}%
  \BibitemOpen
  \bibfield  {author} {\bibinfo {author} {\bibfnamefont {Y.}~\bibnamefont
  {Shi}}, \bibinfo {author} {\bibfnamefont {J.~Z.~J.}\ \bibnamefont {Lim}},
  \bibinfo {author} {\bibfnamefont {H.~S.}\ \bibnamefont {Poh}}, \bibinfo
  {author} {\bibfnamefont {P.~K.}\ \bibnamefont {Tan}}, \bibinfo {author}
  {\bibfnamefont {P.~A.}\ \bibnamefont {Tan}}, \bibinfo {author} {\bibfnamefont
  {A.}~\bibnamefont {Ling}},\ and\ \bibinfo {author} {\bibfnamefont
  {C.}~\bibnamefont {Kurtsiefer}},\ }\bibfield  {title} {\bibinfo {title}
  {Breakdown flash at telecom wavelengths in {{InGaAs}} avalanche
  photodiodes},\ }\href {https://doi.org/10.1364/OE.25.030388} {\bibfield
  {journal} {\bibinfo  {journal} {Optics Express}\ }\textbf {\bibinfo {volume}
  {25}},\ \bibinfo {pages} {30388} (\bibinfo {year} {2017})}\BibitemShut
  {NoStop}%
\bibitem [{\citenamefont {Li}\ \emph {et~al.}(2011)\citenamefont {Li},
  \citenamefont {Wang}, \citenamefont {Huang}, \citenamefont {Chen},
  \citenamefont {Yin}, \citenamefont {Li}, \citenamefont {Zhou}, \citenamefont
  {Liu}, \citenamefont {Zhang}, \citenamefont {Guo}, \citenamefont {Bao},\ and\
  \citenamefont {Han}}]{liAttackingPracticalQuantumkeydistribution2011}%
  \BibitemOpen
  \bibfield  {author} {\bibinfo {author} {\bibfnamefont {H.-W.}\ \bibnamefont
  {Li}}, \bibinfo {author} {\bibfnamefont {S.}~\bibnamefont {Wang}}, \bibinfo
  {author} {\bibfnamefont {J.-Z.}\ \bibnamefont {Huang}}, \bibinfo {author}
  {\bibfnamefont {W.}~\bibnamefont {Chen}}, \bibinfo {author} {\bibfnamefont
  {Z.-Q.}\ \bibnamefont {Yin}}, \bibinfo {author} {\bibfnamefont {F.-Y.}\
  \bibnamefont {Li}}, \bibinfo {author} {\bibfnamefont {Z.}~\bibnamefont
  {Zhou}}, \bibinfo {author} {\bibfnamefont {D.}~\bibnamefont {Liu}}, \bibinfo
  {author} {\bibfnamefont {Y.}~\bibnamefont {Zhang}}, \bibinfo {author}
  {\bibfnamefont {G.-C.}\ \bibnamefont {Guo}}, \bibinfo {author} {\bibfnamefont
  {W.-S.}\ \bibnamefont {Bao}},\ and\ \bibinfo {author} {\bibfnamefont {Z.-F.}\
  \bibnamefont {Han}},\ }\bibfield  {title} {\bibinfo {title} {Attacking a
  practical quantum-key-distribution system with wavelength-dependent
  beam-splitter and multiwavelength sources},\ }\href
  {https://doi.org/10.1103/PhysRevA.84.062308} {\bibfield  {journal} {\bibinfo
  {journal} {Physical Review A}\ }\textbf {\bibinfo {volume} {84}},\ \bibinfo
  {pages} {062308} (\bibinfo {year} {2011})}\BibitemShut {NoStop}%
\bibitem [{\citenamefont {Shen}\ and\ \citenamefont
  {Kurtsiefer}(2025)}]{shenCounteringDetectorManipulation2025}%
  \BibitemOpen
  \bibfield  {author} {\bibinfo {author} {\bibfnamefont {L.}~\bibnamefont
  {Shen}}\ and\ \bibinfo {author} {\bibfnamefont {C.}~\bibnamefont
  {Kurtsiefer}},\ }\bibfield  {title} {\bibinfo {title} {Countering detector
  manipulation attacks in quantum communication through detector
  self-testing},\ }\href {https://doi.org/10.1063/5.0233772} {\bibfield
  {journal} {\bibinfo  {journal} {APL Photonics}\ }\textbf {\bibinfo {volume}
  {10}},\ \bibinfo {pages} {016106} (\bibinfo {year} {2025})}\BibitemShut
  {NoStop}%
\bibitem [{\citenamefont {{Lamas-Linares}}\ and\ \citenamefont
  {Kurtsiefer}(2007)}]{lamas-linaresBreakingQuantumKey2007}%
  \BibitemOpen
  \bibfield  {author} {\bibinfo {author} {\bibfnamefont {A.}~\bibnamefont
  {{Lamas-Linares}}}\ and\ \bibinfo {author} {\bibfnamefont {C.}~\bibnamefont
  {Kurtsiefer}},\ }\bibfield  {title} {\bibinfo {title} {Breaking a quantum key
  distribution system through a timing side channel},\ }\href
  {https://doi.org/10.1364/OE.15.009388} {\bibfield  {journal} {\bibinfo
  {journal} {Optics Express}\ }\textbf {\bibinfo {volume} {15}},\ \bibinfo
  {pages} {9388} (\bibinfo {year} {2007})},\ \Eprint
  {https://arxiv.org/abs/0704.3297} {arxiv:0704.3297} \BibitemShut {NoStop}%
\bibitem [{\citenamefont {Lin}\ \emph {et~al.}(2006)\citenamefont {Lin},
  \citenamefont {Yaman},\ and\ \citenamefont
  {Agrawal}}]{linPhotonpairGenerationFourwave2006}%
  \BibitemOpen
  \bibfield  {author} {\bibinfo {author} {\bibfnamefont {Q.}~\bibnamefont
  {Lin}}, \bibinfo {author} {\bibfnamefont {F.}~\bibnamefont {Yaman}},\ and\
  \bibinfo {author} {\bibfnamefont {G.~P.}\ \bibnamefont {Agrawal}},\
  }\bibfield  {title} {\bibinfo {title} {Photon-pair generation by four-wave
  mixing in optical fibers},\ }\href {https://doi.org/10.1364/OL.31.001286}
  {\bibfield  {journal} {\bibinfo  {journal} {Optics Letters}\ }\textbf
  {\bibinfo {volume} {31}},\ \bibinfo {pages} {1286} (\bibinfo {year}
  {2006})}\BibitemShut {NoStop}%
\bibitem [{\citenamefont {{802.3 WG - Ethernet Working
  Group}}(2022)}]{ieee802_3}%
  \BibitemOpen
  \bibfield  {author} {\bibinfo {author} {\bibnamefont {{802.3 WG - Ethernet
  Working Group}}},\ }\href {{https://standards.ieee.org/ieee/802.3/10422/}}
  {\emph {\bibinfo {title} {{IEEE 802.3-2022. IEEE Standard for Ethernet}}}},\
  \bibinfo {type} {Tech. Rep.}\ (\bibinfo  {institution} {{IEEE Standards
  Association}},\ \bibinfo {year} {2022})\BibitemShut {NoStop}%
\bibitem [{\citenamefont {Rocha}\ \emph {et~al.}(2024)\citenamefont {Rocha},
  \citenamefont {Neves}, \citenamefont {Wanner}, \citenamefont {Takahashi},\
  and\ \citenamefont {{da Cruz}}}]{rochaNelderMeadBasedAlgorithms2024}%
  \BibitemOpen
  \bibfield  {author} {\bibinfo {author} {\bibfnamefont {E.~F.}\ \bibnamefont
  {Rocha}}, \bibinfo {author} {\bibfnamefont {E.~M.}\ \bibnamefont {Neves}},
  \bibinfo {author} {\bibfnamefont {E.~F.}\ \bibnamefont {Wanner}}, \bibinfo
  {author} {\bibfnamefont {R.~H.~C.}\ \bibnamefont {Takahashi}},\ and\ \bibinfo
  {author} {\bibfnamefont {A.~R.}\ \bibnamefont {{da Cruz}}},\ }\bibfield
  {title} {\bibinfo {title} {Nelder-{{Mead Based Algorithms}} for {{Noisy
  Functions}}},\ }in\ \href {https://doi.org/10.1007/978-3-031-77432-4_19}
  {\emph {\bibinfo {booktitle} {Optimization, {{Learning Algorithms}} and
  {{Applications}}}}},\ \bibinfo {editor} {edited by\ \bibinfo {editor}
  {\bibfnamefont {A.~I.}\ \bibnamefont {Pereira}}, \bibinfo {editor}
  {\bibfnamefont {F.~P.}\ \bibnamefont {Fernandes}}, \bibinfo {editor}
  {\bibfnamefont {J.~P.}\ \bibnamefont {Coelho}}, \bibinfo {editor}
  {\bibfnamefont {J.~P.}\ \bibnamefont {Teixeira}}, \bibinfo {editor}
  {\bibfnamefont {J.}~\bibnamefont {Lima}}, \bibinfo {editor} {\bibfnamefont
  {M.~F.}\ \bibnamefont {Pacheco}}, \bibinfo {editor} {\bibfnamefont {R.~P.}\
  \bibnamefont {Lopes}},\ and\ \bibinfo {editor} {\bibfnamefont {S.~T.}\
  \bibnamefont {{\'A}lvarez}}}\ (\bibinfo  {publisher} {Springer Nature
  Switzerland},\ \bibinfo {address} {Cham},\ \bibinfo {year} {2024})\ pp.\
  \bibinfo {pages} {272--286}\BibitemShut {NoStop}%
\bibitem [{\citenamefont {Shi}\ \emph {et~al.}(2020)\citenamefont {Shi},
  \citenamefont {Moe~Thar}, \citenamefont {Poh}, \citenamefont {Grieve},
  \citenamefont {Kurtsiefer},\ and\ \citenamefont
  {Ling}}]{shiStablePolarizationEntanglement2020}%
  \BibitemOpen
  \bibfield  {author} {\bibinfo {author} {\bibfnamefont {Y.}~\bibnamefont
  {Shi}}, \bibinfo {author} {\bibfnamefont {S.}~\bibnamefont {Moe~Thar}},
  \bibinfo {author} {\bibfnamefont {H.~S.}\ \bibnamefont {Poh}}, \bibinfo
  {author} {\bibfnamefont {J.~A.}\ \bibnamefont {Grieve}}, \bibinfo {author}
  {\bibfnamefont {C.}~\bibnamefont {Kurtsiefer}},\ and\ \bibinfo {author}
  {\bibfnamefont {A.}~\bibnamefont {Ling}},\ }\bibfield  {title} {\bibinfo
  {title} {Stable polarization entanglement based quantum key distribution over
  a deployed metropolitan fiber},\ }\href {https://doi.org/10.1063/5.0021755}
  {\bibfield  {journal} {\bibinfo  {journal} {Applied Physics Letters}\
  }\textbf {\bibinfo {volume} {117}},\ \bibinfo {pages} {124002} (\bibinfo
  {year} {2020})}\BibitemShut {NoStop}%
\bibitem [{\citenamefont {{National Environment
  Agency}}(2025{\natexlab{a}})}]{neaTemperature}%
  \BibitemOpen
  \bibfield  {author} {\bibinfo {author} {\bibnamefont {{National Environment
  Agency}}},\ }\href
  {{https://data.gov.sg/datasets/d_66b77726bbae1b33f218db60ff5861f0/view}}
  {\bibinfo {title} {{Air Temperature across Singapore}}},\ \bibinfo
  {howpublished}
  {\url{https://data.gov.sg/datasets/d_66b77726bbae1b33f218db60ff5861f0/view}}
  (\bibinfo {year} {2025}{\natexlab{a}})\BibitemShut {NoStop}%
\bibitem [{\citenamefont {{National Environment
  Agency}}(2025{\natexlab{b}})}]{neaRainfall}%
  \BibitemOpen
  \bibfield  {author} {\bibinfo {author} {\bibnamefont {{National Environment
  Agency}}},\ }\href
  {{https://data.gov.sg/datasets/d_6580738cdd7db79374ed3152159fbd69/view}}
  {\bibinfo {title} {{Rainfall across Singapore}}},\ \bibinfo {howpublished}
  {\url{https://data.gov.sg/datasets/d_6580738cdd7db79374ed3152159fbd69/view}}
  (\bibinfo {year} {2025}{\natexlab{b}})\BibitemShut {NoStop}%
\bibitem [{\citenamefont {Ho}\ \emph {et~al.}(2009)\citenamefont {Ho},
  \citenamefont {{Lamas-Linares}},\ and\ \citenamefont
  {Kurtsiefer}}]{hoClockSynchronizationRemote2009}%
  \BibitemOpen
  \bibfield  {author} {\bibinfo {author} {\bibfnamefont {C.}~\bibnamefont
  {Ho}}, \bibinfo {author} {\bibfnamefont {A.}~\bibnamefont
  {{Lamas-Linares}}},\ and\ \bibinfo {author} {\bibfnamefont {C.}~\bibnamefont
  {Kurtsiefer}},\ }\bibfield  {title} {\bibinfo {title} {Clock synchronization
  by remote detection of correlated photon pairs},\ }\href
  {https://doi.org/10.1088/1367-2630/11/4/045011} {\bibfield  {journal}
  {\bibinfo  {journal} {New Journal of Physics}\ }\textbf {\bibinfo {volume}
  {11}},\ \bibinfo {pages} {045011} (\bibinfo {year} {2009})}\BibitemShut
  {NoStop}%
\bibitem [{\citenamefont {Peh}\ \emph {et~al.}(2026)\citenamefont {Peh},
  \citenamefont {Koh}, \citenamefont {Xu}, \citenamefont {Yeo}, \citenamefont
  {Tan},\ and\ \citenamefont {Kurtsiefer}}]{pehClockSynchronizationWeakly2026}%
  \BibitemOpen
  \bibfield  {author} {\bibinfo {author} {\bibfnamefont {J.~Y.~X.}\
  \bibnamefont {Peh}}, \bibinfo {author} {\bibfnamefont {D.~M.~Z.}\
  \bibnamefont {Koh}}, \bibinfo {author} {\bibfnamefont {Z.}~\bibnamefont
  {Xu}}, \bibinfo {author} {\bibfnamefont {X.~J.}\ \bibnamefont {Yeo}},
  \bibinfo {author} {\bibfnamefont {P.~K.}\ \bibnamefont {Tan}},\ and\ \bibinfo
  {author} {\bibfnamefont {C.}~\bibnamefont {Kurtsiefer}},\ }\href
  {https://doi.org/10.48550/arXiv.2602.18147} {\bibinfo {title} {Clock
  {{Synchronization}} with {{Weakly Correlated Photons}}}} (\bibinfo {year}
  {2026}),\ \Eprint {https://arxiv.org/abs/2602.18147} {arXiv:2602.18147
  [quant-ph]} \BibitemShut {NoStop}%
\bibitem [{\citenamefont {Craddock}\ \emph {et~al.}(2024)\citenamefont
  {Craddock}, \citenamefont {Lazenby}, \citenamefont {Portmann}, \citenamefont
  {Sekelsky}, \citenamefont {Flament},\ and\ \citenamefont
  {Namazi}}]{craddockAutomatedDistributionPolarizationEntangled2024a}%
  \BibitemOpen
  \bibfield  {author} {\bibinfo {author} {\bibfnamefont {A.~N.}\ \bibnamefont
  {Craddock}}, \bibinfo {author} {\bibfnamefont {A.}~\bibnamefont {Lazenby}},
  \bibinfo {author} {\bibfnamefont {G.~B.}\ \bibnamefont {Portmann}}, \bibinfo
  {author} {\bibfnamefont {R.}~\bibnamefont {Sekelsky}}, \bibinfo {author}
  {\bibfnamefont {M.}~\bibnamefont {Flament}},\ and\ \bibinfo {author}
  {\bibfnamefont {M.}~\bibnamefont {Namazi}},\ }\bibfield  {title} {\bibinfo
  {title} {Automated {{Distribution}} of {{Polarization-Entangled Photons Using
  Deployed New York City Fibers}}},\ }\href
  {https://doi.org/10.1103/PRXQuantum.5.030330} {\bibfield  {journal} {\bibinfo
   {journal} {PRX Quantum}\ }\textbf {\bibinfo {volume} {5}},\ \bibinfo {pages}
  {030330} (\bibinfo {year} {2024})}\BibitemShut {NoStop}%
\bibitem [{\citenamefont {Shor}\ and\ \citenamefont
  {Preskill}(2000)}]{shorSimpleProofSecurity2000}%
  \BibitemOpen
  \bibfield  {author} {\bibinfo {author} {\bibfnamefont {P.~W.}\ \bibnamefont
  {Shor}}\ and\ \bibinfo {author} {\bibfnamefont {J.}~\bibnamefont
  {Preskill}},\ }\bibfield  {title} {\bibinfo {title} {Simple {{Proof}} of
  {{Security}} of the {{BB84 Quantum Key Distribution Protocol}}},\ }\href
  {https://doi.org/10.1103/PhysRevLett.85.441} {\bibfield  {journal} {\bibinfo
  {journal} {Physical Review Letters}\ }\textbf {\bibinfo {volume} {85}},\
  \bibinfo {pages} {441} (\bibinfo {year} {2000})}\BibitemShut {NoStop}%
\end{thebibliography}%

\appendix

\section{Methods}
\label{appendix:methods}
\label{appendix:setup}
\label{appendix:copropagation}
\label{appendix:source}

We perform the BBM92 QKD protocol between Alice and Bob in an asymmetric configuration, where the polarization-entangled photon pair source is housed locally at Alice.
This is isomorphic to BB84 with source replacement, without requiring active basis selection at Alice~\cite{bennettQuantumCryptographyBell1992,shorSimpleProofSecurity2000}.

\subsection{Pair source}

\begin{figure*}[!t]
  \centering
  \includegraphics[width=0.9\linewidth]{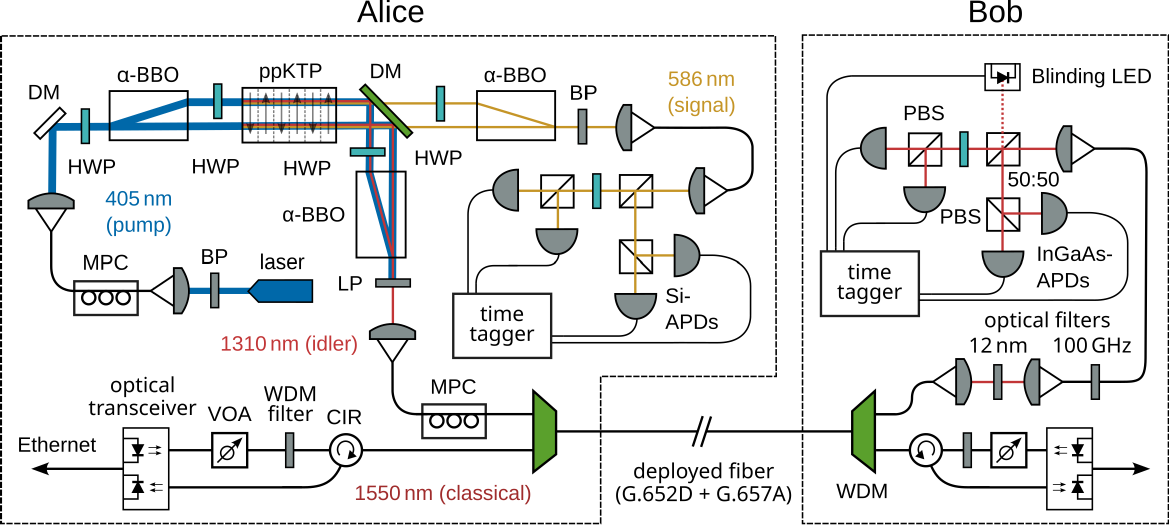}
  \caption{\label{setup-detailed}
    Full schematic of the experimental QKD setup with the non-degenerate entangled photon pair source and passive beamsplitter polarization analyzer. A co-propagating classical authenticated channel is used for photon pair coincidence tracking, frequency compensation, and other QKD subroutines.
    DM:~Dichroic mirror; LP:~Longpass filter; BP:~Bandpass filter.
  }
\end{figure*}

Highly wavelength-asymmetric photon pairs are generated by Type-0 spontaneous parametric down-conversion (SPDC) using a periodically-poled potassium titanyl phosphate (ppKTP) crystal pumped by a continuous-wave laser, following the scheme
$$
405\,\text{nm} \rightarrow 586\,\text{nm} + 1310\,\text{nm}
$$
as illustrated in Fig.~\ref{setup-detailed}.
The linear displacement interferometric configuration of the pair source produces the Bell state $\ket{\Phi^+} = (\ket{HH} + \ket{VV})/\sqrt{2}$ by spatially overlapping the two down-conversion beams using a pair of $\alpha{}$-BBO crystals.
The signal 586\,nm and idler 1310\,nm photons are wavelength-separated with a dichroic mirror.

At a pump power of 8.1\,mW, we measured 150,000 photon pairs/s locally with a pair of APDs.
The high asymmetry in down-conversion wavelengths results in an intrinsically narrow bandwidth of 0.7\,nm (120\,GHz) for the 1310\,nm idler light, without the use of additional spectral filtering optics~\cite{shenDistributingPolarizationEntangled2022}.

\subsection{Deployed fiber}
\label{appendix:otdr:semb}

The deployed fiber is a mix of G.652D- and G.657A-compatible optical fibers designed for transmission at 1550\,nm and a zero-dispersion wavelength of 1310\,nm~\cite{itutg652,itutg657}.
The total fiber attenuation at 1310\,nm is measured to be $11.5$\,dB via optical time-domain reflectometry (Anritsu MT9083) as shown in Fig.~\ref{system:otdr:semb}, of which $10.0$\,dB is attributed to the fiber itself and the remaining $1.5$\,dB to splicing and mating losses.

\subsection{Polarization analyzer}

A free-space non-polarizing 50:50 beamsplitter randomly selects either the rectilinear (H/V) or diagonal (D/A) polarization measurement basis for the received light, with a motorized fiber polarization controller (MPC) performing active compensation of polarization rotations in the fiber for basis agreement between both parties.
The pair correlations are used for secret key extraction.

\subsection{Transceiver optical spectrum}
\label{appendix:osa}

\begin{figure*}[!t]
\begin{minipage}[t]{0.48\textwidth}
  \vspace{0pt}
  \centering
  \includegraphics[width=0.9\linewidth]{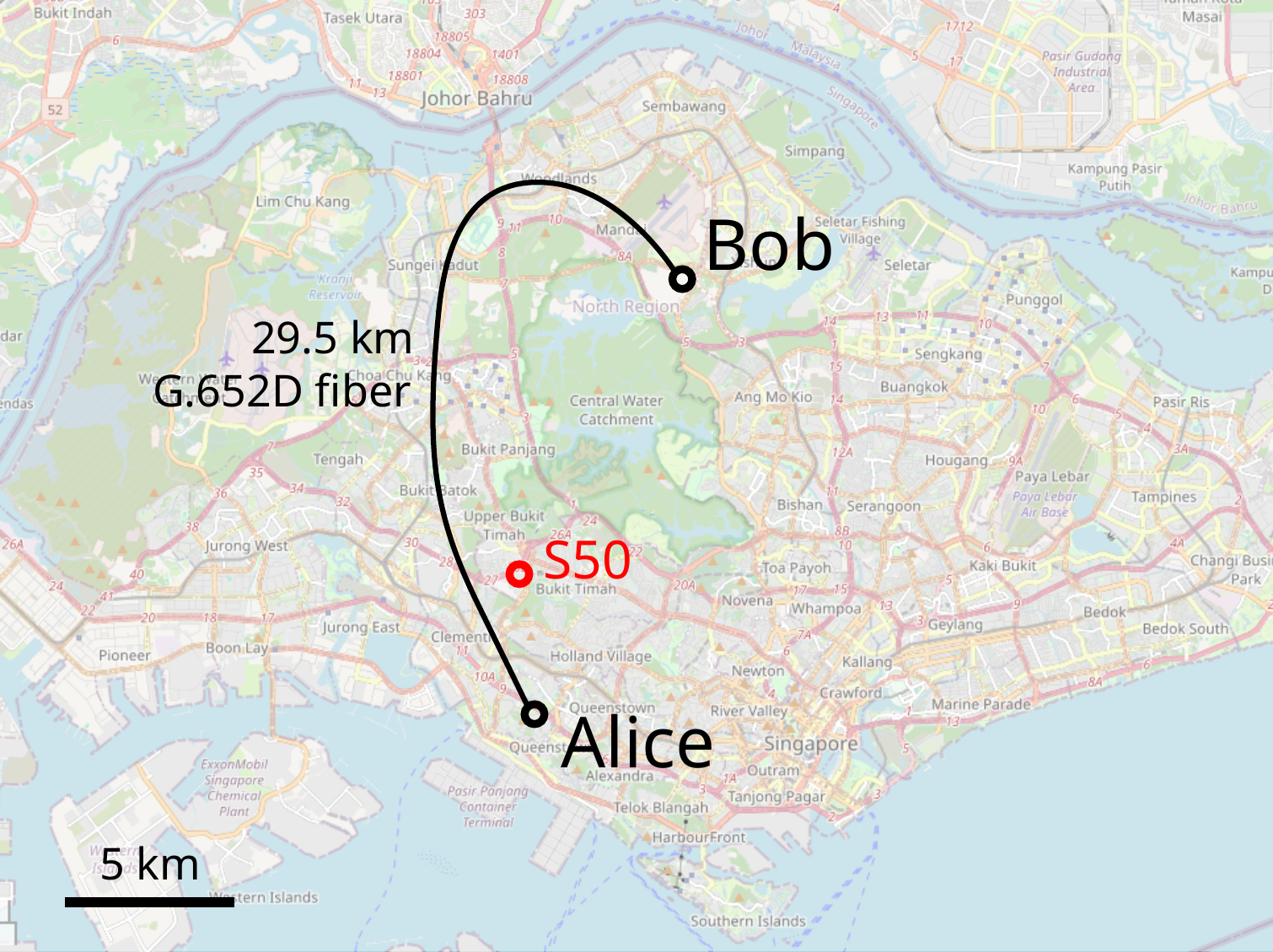}
  \includegraphics[width=0.9\linewidth]{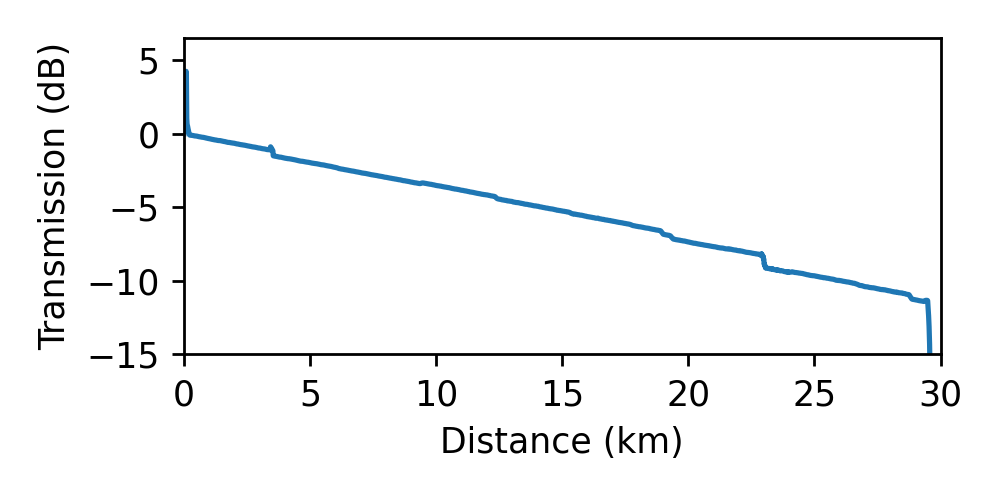}
  \caption{\label{system:otdr:semb}
  Bird's-eye view of both QKD nodes (at Centre for Quantum Technologies, and at NetLink Sembawang Central Office) connected by a 29.5\,km deployed fiber link with a cumulative loss of $11.5$\,dB for light at 1310\,nm wavelength.
  Correlations in QKD system performance with atmospheric weather conditions were investigated using temperature, humidity, and rainfall data from the nearby S50 Clementi weather station, marked in red.
  Map data {\footnotesize\textcopyright{}} OpenStreetMap~(\url{https://www.openstreetmap.org/copyright}).
  }
\end{minipage}
\hfill
\begin{minipage}[t]{0.48\textwidth}
  \vspace{0pt}
  \centering
  \includegraphics[width=\linewidth]{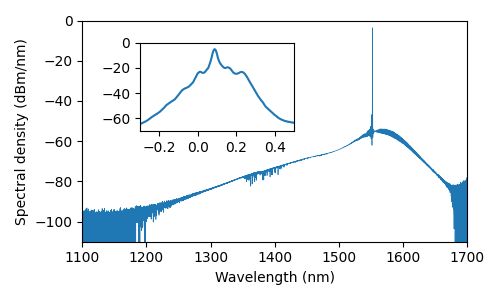}
  \caption{\label{osa}
    Spectral power density of the 1550\,nm transceiver measured by using an optical spectrum analyzer (Yokogawa AQ6370E) at 0.1\,nm resolution, with the inset showing the spectrum peak with a 1550.2\,nm wavelength offset.
  }
\end{minipage}
\end{figure*}

The spectrum of the C-band transceiver is shown in Fig.~\ref{osa}, measured by tapping one of the dual-simplex channels with a 50:50 fiber beamsplitter. The transceiver has a maximum power of -0.7\,dBm, with a -30\,dB bandwidth of 0.4\,nm and sidebands 43.2\,dB below the carrier peak.

O-band emission is present in the transceiver with a measured spectral power density of -83\,dBm/nm.
No excess detector counts attributable to residual O-band emission were observed, after suppression using an inline wavelength-division multiplexer (WDM).

\subsection{Blinding countermeasure}

The blinding countermeasure is performed using self-testing~\cite{shenCounteringDetectorManipulation2025}.
Light from an infrared LED near 940\,nm wavelength is coupled into the polarization analyzer, triggered by current pulses from the S-Fifteen Instruments TDC2 time tagger. We use the self-seeding protocol with a test duty cycle of $2^{-9}$ and pulse widths of 512\,ns.

\clearpage

\end{document}